\documentclass[prl,twocolumn,groupedaddress]{revtex4}
\usepackage{graphicx}
\usepackage{amsmath}
\usepackage{amssymb}
\usepackage{bm}
\usepackage{color}
\usepackage{comment}
\usepackage{hyperref}
\usepackage{tabularx}
\usepackage{multirow}
\usepackage{braket}
\usepackage{epstopdf}
\usepackage{physics}

\usepackage{stackengine}

\newcolumntype{C}[1]{>{\centering\arraybackslash}m{#1}}

\newcommand{\be}{\begin{equation}}
\newcommand{\ee}{\end{equation}}
\newcommand{\bea}{\begin{eqnarray}}
\newcommand{\eea}{\end{eqnarray}}

\begin{document}
\title{Measuring chirality and chiral domains in superconductors by diode effects}

\author{Ziyang Ding}
\author{Quanxin Hu}
\author{Guoliang Guo}
\author{Hong Ding}
\email{dingh@sjtu.edu.cn}
\author{Noah F. Q. Yuan}
\email{yuanfanqi@sjtu.edu.cn}
\affiliation{Tsung-Dao Lee Institute, Shanghai Jiao Tong University, Shanghai 201210, China}
\affiliation{School of Physics and Astronomy, Shanghai Jiao Tong University, Shanghai 200240, China}

\begin{abstract}
We propose the Josephson diode effect as a phase-sensitive probe of chirality in a multiband superconductor with spontaneous time-reversal symmetry breaking. The setup consists of a superconducting tip tunnel-coupled to the multiband superconductor. The mechanism is the interference between Cooper-pair tunneling processes involving different bands of the multiband condensate. Since the diode efficiency reverses sign across a chiral domain wall, a scanning-tip measurement can map the chiral domain structure.
\end{abstract}
\maketitle

\textit{\textcolor{blue}{Introduction}}---
The supercurrent diode effect (SDE) is a nonreciprocal phenomenon \cite{ando2020} in which the magnitude of the critical current depends on the direction of the supercurrent. It requires the breaking of time-reversal symmetry (TRS) together with all spatial symmetries that reverse the current direction, most notably inversion. The SDE has been studied both in single superconductors
\cite{yuan, ikeda, ilic, he0, he, Zinkl2022, Lou2025, Ge2026} and in heterostructures
\cite{pal, noneq, souto, general-theory, JHu}. In Josephson junctions (JJs), the SDE manifests as the Josephson diode effect (JDE), and its standard mechanism is higher-order harmonics in the current-phase relation (CPR) \cite{chen2018,pal, noneq, souto, general-theory, JHu}.

Here we propose the JDE as a probe of chirality in multiband superconductors. Spontaneous time-reversal-symmetry breaking (TRSB) and chiral superconductivity have been theoretically discussed and experimentally searched for in iron-based~\cite{MaitiChubukov2013,Grinenko2020,Matsuura2023,Roppongi2025}, cuprate~\cite{Zhao2023,Volkov2022}, heavy-fermion~\cite{Schemm2014,Avers2020UPt3,Li2013URu2Si2,Gu2025UTe2}, and engineered heterostructure~\cite{Han2025,Yi2024,TMDSC,guerci} systems, while existing probes such as muon spin relaxation, Kerr rotation, and spontaneous edge currents either are indirect or require extra conditions such as topological boundary states. A phase-sensitive, local probe is therefore desirable.

\begin{figure}
\includegraphics[width=\columnwidth]{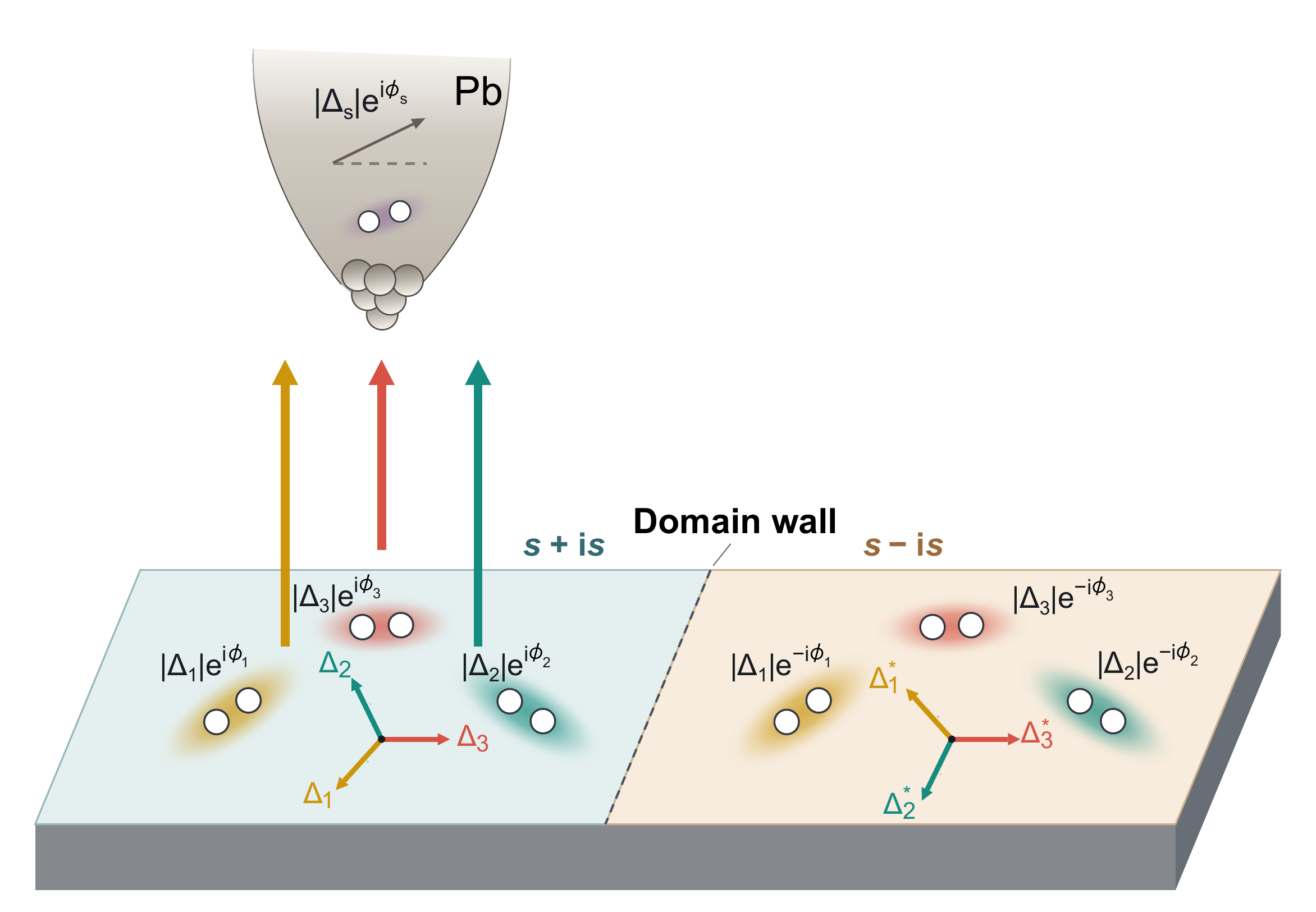}
\caption{
Schematic of the setup: an $s$-wave superconducting tip (phase $\phi_s$) coupled to a three-band superconductor with condensate phases $\phi_1,\phi_2,\phi_3$.}\label{fig1}
\end{figure}

In the junction formed by a superconducting tip and the multiband superconductor (Fig.~\ref{fig1}), a Cooper pair can tunnel from the tip into one band, and the Josephson current is the coherent superposition of these tunneling paths. The interference of multiband tunnelings is constrained by TRS. When TRS is preserved, the relative phases of the condensates are locked to $0$ or $\pi$, and the interference leads to a vanishing JDE. In the TRSB phase, the tunneling paths acquire generic relative phases and the interference becomes nontrivial, characterized by a single condensate chiral angle $\alpha\in(0,\pi)$. The resulting diode efficiency is proportional to $\sin\alpha$, making the JDE a nonreciprocal fingerprint of TRSB.

\begin{figure}
\includegraphics[width=\columnwidth]{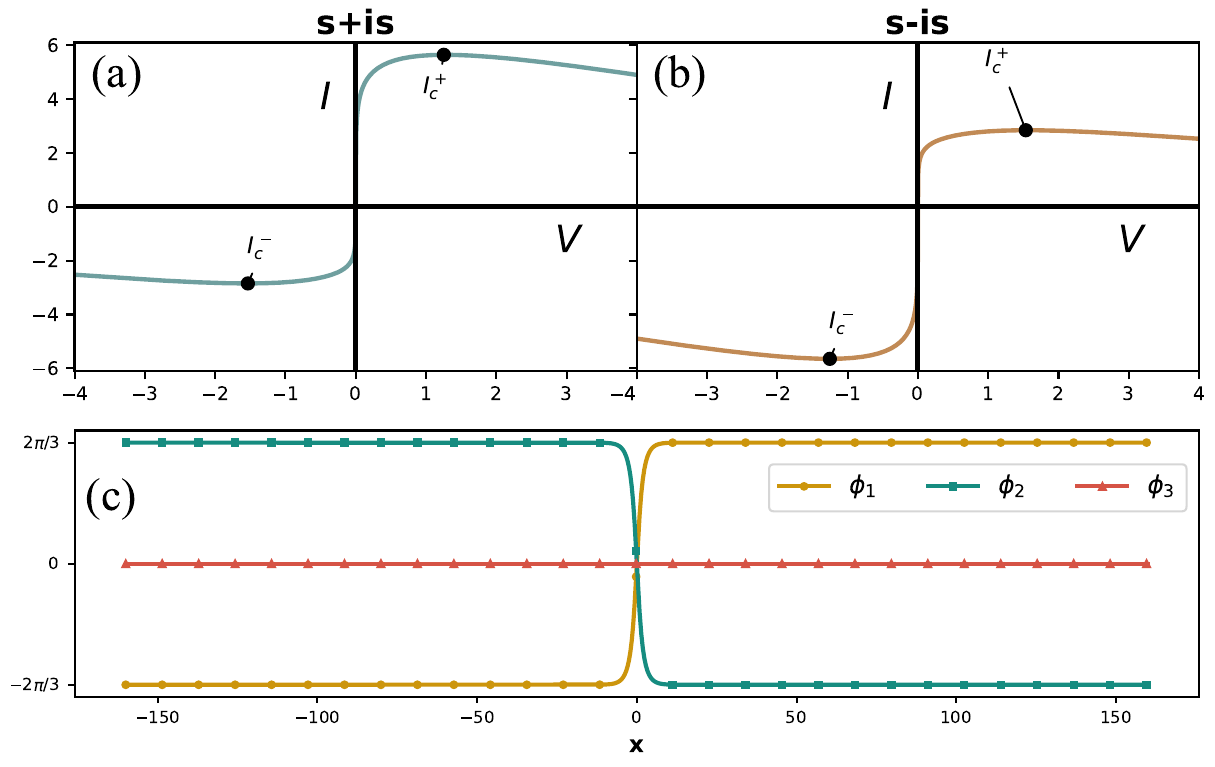}
\caption{
(a,b) $I$--$V$ relations in domains of opposite chirality.
Here $K_1=0.25$, $K_2=0.10$, $K_3=0.20$, and
$k_BT/K=0.20$.
(c) Corresponding domain-wall profile with two opposite domains
$(\phi_1,\phi_2,\phi_3)=(-\alpha,+\alpha,0)$ and
$(+\alpha,-\alpha,0)$. Here
$\alpha=2\pi/3$, $\rho_{1,2,3}=1$, and $V_{13,23,12}=-0.25$ in Eq.~\eqref{eq:general}.
}\label{fig2}
\end{figure}

In this work, we first formulate the model and analyze its symmetries. In the TRSB state we calculate the diode efficiency for the Josephson junction formed by the tip and the multiband superconductor, obtaining an explicit formula in terms of the chirality, the tip couplings, the Leggett mode, and temperature. We then discuss chiral domains and domain walls. Finally, we discuss the effects of thermal phase transitions and quantum fluctuations. The main qualitative results are summarized in Figs.~\ref{fig2}(a)-(c): domains of opposite chirality give opposite diode efficiencies, and the efficiency changes sign across a domain wall, so a scanning-tip measurement maps the chiral domain structure.

\textit{\textcolor{blue}{Model and symmetry analysis}}---
We consider a small Josephson junction between an $s$-wave superconducting tip with phase $\phi_s$ and a three-band superconductor with condensate phases $\phi_1,\phi_2,\phi_3$. For example, in an iron-based superconductor \cite{Fe,MaitiChubukov2013,Grinenko2020,Matsuura2023,Roppongi2025}, the three bands are the $d_{xz}$, $d_{yz}$, and $d_{xy}$ orbitals, with the first two forming a point-group doublet. We first consider uniform phases in a single chiral domain, where the U(1) gauge freedom allows us to choose band 3 as the phase reference and set $\phi_3=0$. The total free energy is thus $U=U_0+U_K$, with
\begin{equation}\label{eq:U}
\begin{aligned}
U_0
&=
-J_0(\cos\phi_1+\cos\phi_2)
+J_c\cos(\phi_1-\phi_2),
\\
U_K
&=
-\sum_{j=1}^{3}K_j\cos(\phi_s-\phi_j),
\end{aligned}
\end{equation}
where $J_0$ is the Josephson coupling between the reference band 3 and each band of the doublet, $J_c>0$ is the coupling within the doublet, and $K_j>0$ are the tip couplings. The internal free energy $U_0$ involves only the multiband condensate, and the tip enters through $U_K$, which couples each condensate to the phase of the tip.

There are two types of $\mathbb{Z}_2$ symmetries that could flip the current direction. First, the time reversal symmetry that reverses the sign of all phases,
\begin{equation}
\mathcal T:\quad
(\phi_1,\phi_2,\phi_s)\to-(\phi_1,\phi_2,\phi_s).
\end{equation}
Second, the emergent symmetry in orbital space. In our case, it is an orbital-mirror operation that exchanges the two doublet bands and simultaneously exchanges their tip couplings, $\mathcal M:(\phi_1,\phi_2,K_1,K_2)\to(\phi_2,\phi_1,K_2,K_1)$.

The full free energy is invariant under $\mathcal T$.
The internal energy $U_0$ is invariant under both $\mathcal{T}$ and $\mathcal{M}$ operations, while the tip term preserves $\mathcal M$ only when the two doublet couplings coincide, $K_1=K_2$.

We first analyze the minima of $U_0$. 
The trivial minimum has all three phases aligned or anti-aligned, $\phi_1=\phi_2=0$ when $J_0>0$ and $\phi_1=\phi_2=\pi$ when $J_0<0$, with energy $E_{\rm triv}=-2|J_0|+J_c$. 
When the doublet coupling is strong enough $J_c>|J_0|/2$, two TRSB minima appear at $\phi_1=-\phi_2=\alpha$, where $\cos\alpha=J_0/(2J_c)$. 
These two minima are degenerate at energy $E_{\rm TRSB}=-J_c-J_0^2/(2J_c)$, carry opposite chirality, and are exchanged by $\mathcal T$ or $\mathcal M$.

Then we consider Cooper pairs tunneling between the sample and the tip.
First-order (i.e. tree-level processes) Cooper-pair tunneling produces a phase offset in the CPR, but in the first harmonic this offset can be absorbed into the tip phase. A nonreciprocal response therefore requires the interference of second-order processes (i.e. loop level), mediated by phase fluctuations.

The phase fluctuations around each TRSB minimum organize into two collective modes: the common-phase mode $\chi=(\phi_1+\phi_2)/2$, in which the doublet oscillates in phase relative to the reference band, and the anti-phase Leggett mode $a=(\phi_1-\phi_2)/2$, in which the two doublet bands counter-rotate. Near the TRSB minimum, where $\chi=0$ and $a=\pm\alpha$, we expand in the small fluctuations $\delta\chi\equiv\chi$ and $\delta a\equiv a\mp\alpha$. The internal potential is then
\begin{equation}
U_0=E_{\rm TRSB}+\frac12 M_\chi(\delta\chi)^2+\frac12 M_a(\delta a)^2,
\end{equation}
with gap coefficients
$M_\chi={J_0^2}/{J_c}$ and $
M_a=4J_c-{J_0^2}/{J_c}.$
The TRSB state is stable when $M_a>0$, i.e., $J_c>|J_0|/2$.

These ingredients lead to the central result of the diode efficiency, defined as $\eta\equiv(|I_c^{+}|-|I_c^{-}|)/(|I_c^{+}|+|I_c^{-}|)$ in terms of the critical currents $I_{c}^{\pm}$ in the two directions. %A nonzero diode efficiency requires $\mathcal T$ and other emergent symmetries (such as $\mathcal M$) to be broken. 
In the regime of robust TRSB ($M_a\gg K_j$) and weak orbital-mirror breaking ($|K_1-K_2|\ll K_1+K_2$),
\begin{equation}
\eta \simeq -\,\frac{K_1^2-K_2^2}{M_a\,\mathcal E}\,\tan\alpha.
\label{eq:eta}
\end{equation}
Here $\mathcal E$ is a temperature-dependent energy scale due to thermal fluctuations. In the phase-diffusion regime, $k_BT\gg K,K'$, this energy scale is set by temperature, $\mathcal E\simeq k_BT/0.3$. In the low-temperature regime, $k_BT\ll K,K'$, this scale is instead set by the effective tip-sample coupling, $\mathcal E\simeq K_3+(K_1+K_2)\cos\alpha$.

The diode efficiency has a simple symmetry profile. It is odd under chirality flip $\alpha\to-\alpha$, and hence vanishes when time-reversal symmetry is restored.

\textit{\textcolor{blue}{Josephson diode effect mediated by Leggett modes}}---
We now derive the effective potential of the tip-sample Josephson junction when the TRSB state is stable against the tip-sample couplings ($M_a\gg K_j$). 

We integrate out the sample phases $e^{-U_{\rm eff}/k_BT}=\int\mathcal D\phi_1\mathcal D\phi_2\,e^{-U(\phi_1,\phi_2;\phi_s)/k_BT}$ to find the effective Josephson potential $U_{\rm eff}$ of tip phase.
If TRS is preserved, the resulting effective potential is even in $\phi$, and the diode effect vanishes.
The saddle-point expansion about the TRSB minimum $(\alpha,-\alpha)$ gives an effective potential with two leading harmonics,
\begin{equation}
U_{\rm eff}
=-{\rm Re}(\mathcal Ae^{i\phi_s}+\mathcal Be^{2i\phi_s})
=
-K\cos\phi-K'\cos(2\phi+\theta),
\label{eq:Ueff}
\end{equation}
where the tip phase $\phi=\phi_s+\arg\mathcal{A}$ has been redefined so that the first harmonic becomes a pure cosine, $K=|\mathcal A|$, $K'=|\mathcal B|$, and $\theta=\arg\mathcal B-2\arg\mathcal A$. The first harmonic is tree-level $\mathcal A=K_3+K_1e^{-i\alpha}+K_2e^{i\alpha}$, while the second harmonic is one-loop $\mathcal B=(K_1-K_2)\bigl(K_2e^{2i\alpha}-K_1e^{-2i\alpha}\bigr)/(4J_c\sin^2 2\alpha)$. 
Constant terms independent of $\phi$ have been dropped.

Under $\mathcal T$, $\alpha\to-\alpha$, so $\mathcal A\to\mathcal A^*$ and $\mathcal B\to\mathcal B^*$. The amplitudes $K$ and $K'$ are therefore $\mathcal T$-even, while the harmonic phase flips sign, $\theta\to-\theta$. A $\mathcal T$-symmetric effective potential has $\theta=0$ or $\pi$. The factor $K_2e^{2i\alpha}-K_1e^{-2i\alpha}$ carries the time-reversal information. In a TRS state $\alpha=0$, $\mathcal A,\mathcal{B}$ are real, and $\theta=0$ or $\pi$. In the TRSB state these factors are generic complex numbers, allowing $\theta$ to move away from trivial values. 
The factor $K_1-K_2$ is where the orbital mirror $\mathcal{M}$ enters. When orbital mirror symmetry is preserved $K_1=K_2$, $\mathcal B=0$ and the diode is dark even in the chiral phase. 
Thus a finite diode response requires both broken $\mathcal T$ and broken $\mathcal M$, and a generic $\theta\in(0,\pi)$ is a direct signature of this combined symmetry breaking.

The total current through the small tip junction has three contributions: the Josephson supercurrent $I(\phi)=(2e/\hbar)U_{\rm eff}'(\phi)$, a displacement current through the junction capacitance $C$, and an ohmic quasiparticle current through the junction resistance $R$. This leads to the resistively and capacitively shunted junction (RCSJ) model with a stochastic thermal noise $\xi(t)$,
\begin{equation}\label{eq:RCSJ}
RC\ddot{\phi}+\dot{\phi}+\mu U_{\rm eff}'(\phi)=2eI_0R/\hbar+\xi(t),
\end{equation}
where $\mu=(2e/\hbar)^2R$ is the mobility and $I_0$ is the external bias current. The thermal environment provides white noise with $\langle\xi(t)\rangle=0$ and $\langle\xi(t)\xi(t')\rangle=2\mu k_BT\delta(t-t')$.

At low temperatures, $k_BT\ll K,K'$, thermal noise can be neglected and the efficiency is controlled by the shape of the potential alone. Because the second harmonic is much weaker than the first, $K'\ll K$, the critical currents $I_c^\pm$ are reached near $\phi\approx\pm\pi/2$, where the first harmonic is extremal and the second harmonic provides an antisymmetric correction. Evaluating the critical current on the two sides gives the simple low-temperature result $\eta=-2(K'/K)\sin\theta$, which depends on the two amplitudes only through their ratio and on the harmonic phase. In the TRS state $\eta=\sin\theta=0$, as expected.

%At high temperatures, $k_BT\gg K,K'$, phase diffusion dominates and the diode efficiency is reduced by thermal fluctuations.

At high temperatures, $k_BT\gg K,K'$, thermal fluctuations dominate the phase dynamics. In the overdamped limit ($t\gg RC$), the stochastic RCSJ equation~\eqref{eq:RCSJ} reduces to the Langevin equation
\begin{equation*}
\dot\phi=-\mu F'(\phi)+\xi(t),
\qquad
F(\phi)\equiv U_{\rm eff}(\phi)-\frac{\hbar}{2e}I_0\phi.
\end{equation*}
Equivalently, the phase distribution function $P(\phi,t)$ obeys the Fokker--Planck equation (FPE)
\begin{equation*}
\partial_t P(\phi,t)=\mu\partial_\phi\!\left[F'(\phi)P+k_BT\,\partial_\phi P\right].
\end{equation*}
In the stationary state, $P(\phi,t)\to P_{\rm ss}(\phi)$, and the averaged Josephson current and voltage are
\begin{equation*}
I\equiv\langle I[\phi]\rangle=\frac{2e}{\hbar}\langle U_{\rm eff}'(\phi)\rangle,
\quad
V\equiv\frac{\hbar}{2e}\langle\dot\phi\rangle=-\frac{\hbar\mu}{2e}\langle F'(\phi)\rangle,
\end{equation*}
where $I[\phi]=(2e/\hbar)U_{\rm eff}'(\phi)$ is the instantaneous Josephson current and $\langle\cdot\rangle\equiv\int d\phi\,P_{\rm ss}(\phi)(\cdot)\big/\int d\phi\,P_{\rm ss}(\phi)$ is the stationary average.

In terms of Fourier components $P_{\rm ss}(\phi)=\sum_n P_n e^{in\phi}$ and $U_{\rm eff}(\phi)=\sum_n U_n e^{in\phi}$, with $P_0=1$, $U_0=0$, $U_{\pm 1}=-K/2$, and $U_{\pm 2}=-(K'/2)e^{\pm i\theta}$, the averaged Josephson current and voltage are
\begin{equation}\label{eq:I-fourier}
I=\frac{2e}{\hbar}\sum_{n\neq 0}in\,U_n P_{-n},
\quad
V=RI_0-\frac{2eR}{\hbar}\sum_{n\neq 0}in\,U_n P_{-n},
\end{equation}
and the FPE becomes the recursion relation
\begin{equation}\label{eq:recursion}
P_n=-\frac{1}{k_BT(n+i\gamma)}\sum_{m\neq 0}m\,U_m\,P_{n-m},
\quad
\gamma\equiv\frac{I_0R}{V_c},
\end{equation}
with $V_c\equiv(2eR/\hbar)k_BT$ the characteristic thermal voltage. Since the Josephson contribution is parametrically smaller than the ohmic one in this regime, $I\ll V/R$, the bias voltage is ohmic at leading order, $V\simeq I_0R$.

Expanding $P_n$ in powers of $K/k_BT$ and $K'/k_BT$ to the third order, and substituting $V\simeq I_0R$, we find $I$-$V$ relation in the phase diffusion regime
\begin{align}
I &= \frac{1}{2}I_K^2R\cdot\frac{V}{V_c^2+V^2}
+\frac{1}{2}I_{K'}^2R\cdot\frac{V}{4V_c^2+V^2}\nonumber\\
&\quad-\frac{3}{4}I_K^2I_{K'}R^2\cdot
\frac{V}{V_c^2+V^2}\cdot\frac{V}{4V_c^2+V^2}\cdot\sin\theta,\label{eq:IV}
\end{align}
with $I_K=2eK/\hbar$ and $I_{K'}=4eK'/\hbar$. In practice, the measurement time $\tau$ of current and voltage should be much longer than the RC time, $\tau\gg RC$.

The first two terms in Eq. (\ref{eq:IV}) describe the phase-diffusion response to each harmonic separately~\cite{ivanchenko}, while the third term is the interference between the two harmonics, the only one sensitive to the harmonic phase, and is therefore responsible for the JDE.

The first two terms describe the phase-diffusion response to each harmonic separately and have been derived in Ref.~\cite{ivanchenko}. The third term is the interference between the two harmonics, the only one sensitive to the harmonic phase, and is therefore responsible for the JDE.

The analytical result agrees with the $I$--$V$ relation obtained from numerical solution of the RCSJ model, as shown in Fig.~\ref{fig2}(a) and (b). 
The steady current develops an asymmetric response with extrema at $V=\pm V_c$, and the resulting diode efficiency is thermally suppressed as $\eta=-0.3I_{K'}R\sin\theta/V_c\propto 1/T$. 
Substituting the closed forms of $K$ and $K'$ and taking the limit of weak orbital-mirror breaking, this reproduces Eq.~\eqref{eq:eta}.

\textit{\textcolor{blue}{Chiral domains and domain walls}}---
The analysis so far assumes uniform sample phases. A TRSB state can, however, contain domains of opposite chirality separated by domain walls, and the small tip makes the junction a local probe of this structure. To describe the domains we restore the phase stiffness of the doublet and add the gradient term $U_{\rm grad}=(\rho/2)\int d^d r\,[(\nabla\phi_1)^2+(\nabla\phi_2)^2]$, where $\rho$ is the common stiffness of bands 1 and 2, as required by $\mathcal M$, and $d=2$ is the spatial dimension. In terms of the common-phase mode $\chi=(\phi_1+\phi_2)/2$ and the anti-phase mode $a=(\phi_1-\phi_2)/2$, the stiffness takes the diagonal form $U_{\rm grad}=\rho\int d^d r\,\bigl[(\nabla\chi)^2+(\nabla a)^2\bigr]$, with no cross term. The orbital mirror acts as $\chi\to\chi$ and $a\to-a$, so both the internal energy and the gradient term are invariant.

A domain wall is a soliton solution in the relative phase $a$, with the common-phase mode frozen at $\chi=0$, as shown in Fig.~\ref{fig2}(c). The profile $a(x)$ interpolates between the two TRSB minima, $a(-\infty)=-\alpha$ and $a(+\infty)=+\alpha$, and minimizes the total free energy $U_{\rm tot}=U_{\rm grad}+U_0$. The first integral of the Euler--Lagrange equation gives the wall width $\xi_a=\sqrt{\rho S/M_a}$, where $S$ is the sample area. The wall separates regions of opposite chirality and is itself a localized region where the chiral order parameter changes sign. Under the orbital-mirror or time-reversal operation, a wall of one chirality is mapped onto a wall with opposite chirality.

At the wall center $a=0$, the Leggett gap coefficient $M_a$ is negative, and the Gaussian approximation breaks down. A quantitative evaluation of $K'$ there requires the full soliton fluctuation spectrum, usually by numerical methods.
Nevertheless, the functional form of effective potential Eq. (\ref{eq:Ueff}) remains valid, and the qualitative prediction is robust: a domain wall is a line across which the diode efficiency changes sign, so a scanning-tip JDE measurement would map out the chiral domain structure of a TRSB superconductor.

\textit{\textcolor{blue}{General multiband model with spatial gradients}}---
The symmetric model \eqref{eq:U} captures the essential physics. We now show that the same structure survives in the most general multiband model. The total free energy is
\begin{equation}\label{eq:general}
\begin{aligned}
U_{\rm tot}&=\frac12\int d^2 r\left\{ \sum_{j}\rho_j(\nabla\phi_j)^2-\sum_{ij}V_{ij}\cos(\phi_i-\phi_j)\right\}\\
&\quad-\int d^2 r\sum_{j}K_j\cos(\phi_s-\phi_j),
\end{aligned}
\end{equation}
where $\rho_j$ is the stiffness for phase $\phi_j$, $V_{ij}=V_{ji}$ is the interband Josephson coupling, $K_j$ are the tip couplings, and $\phi_s$ is the superconducting tip phase. Both $V_{ij}=V_{ij}(\bm r)$ and $K_j=K_j(\bm r)$ can be spatially dependent.

When the internal free energy develops two degenerate uniform TRSB minima at $\pm\{\alpha_j\}$, we integrate out the multiband superconductor phases $\phi_j$ by expanding around one of these minima. The effective potential again takes the two-harmonic form $U_{\rm eff}=-{\rm Re}(\mathcal Ae^{i\phi_s}+\mathcal Be^{2i\phi_s})$. Redefining the tip phase as $\phi=\phi_s+\arg\mathcal A$ makes the first harmonic a pure cosine, and we obtain the functional form of effective potential Eq. (\ref{eq:Ueff}). The first-harmonic amplitude $\mathcal A=\int d^2 r\sum_{j}K_j(\bm r)e^{-i\alpha_j}$ retains its tree-level form, in which each tip coupling enters with the phase of the corresponding condensate. The second-harmonic amplitude $\mathcal B$ is the coherent sum of the Leggett-mode loop contributions; unlike the symmetric model, no emergent orbital symmetry generally simplifies its expression.

As in the symmetric case, the diode efficiency is odd under the chirality flip $\{\alpha_j\}\to\{-\alpha_j\}$, whether the flip is generated by time reversal or by crossing a domain wall. A scanning-tip map can therefore resolve the chiral domain structure in the general multiband model.

\textit{\textcolor{blue}{Thermal fluctuations near critical temperature}}---
As temperature $T$ increases and approaches the Josephson critical temperature $T_J$, the Josephson couplings vanish. This transition is described by a Ginzburg--Landau free energy for the junction, $F=F_0-\gamma_1\Delta_s^*\Delta_0-\gamma_2(\Delta_s^*\Delta_0)^2+\mathrm{c.c.}+\dots$, where $F_0$ is the free energy in the absence of Josephson coupling, $\Delta_{s,0}$ are the order parameters for the tip and the multiband superconductor in the coupling region, and $\gamma_{1,2}\in\mathbb{C}$ are the coupling coefficients for Cooper-pair tunnelings across the weak link \cite{pal}.

This free energy again maps onto the effective potential \eqref{eq:Ueff} after identifying the phase $\phi=\phi_2-\phi_1+\arg\gamma_1$, the two Josephson amplitudes $K=2|\gamma_1||\Delta_s\Delta_0|$ and $K'=2|\gamma_2||\Delta_s\Delta_0|^2$, and the harmonic phase $\theta=\arg\gamma_2-2\arg\gamma_1$. Since the order-parameter amplitudes vanish as $|\Delta_{0,s}|\propto\sqrt{T_J-T}$ in the tip-sample coupling region \cite{26,27,28,29}, the efficiency exhibits a linear temperature dependence near $T_J$, $\eta=-|\gamma_2/\gamma_1|\,|\Delta_0\Delta_s|\sin\theta\propto(T_J-T)$, and vanishes at the transition.

\textit{\textcolor{blue}{Quantum fluctuations at low temperatures}}---
At $T=0$ the RCSJ model \eqref{eq:RCSJ} needs to be quantized \cite{Martinis,weiss}. For an isolated junction, the system is described by the Hamiltonian $H_0=\hat Q^2/(2C)+U_{\rm eff}(\hat\phi)$ with $[\hat\phi,\hat Q]=2ie$, where $\hat\phi$ and $\hat Q$ are conjugate operators for the phase and the Cooper-pair charge.
The energy level spacing of quantum states is set by the characteristic energy scale $k_BT_*\equiv\sqrt{E_CE_J}$, where $E_C=(2e)^2/(2C)$ is the charging energy and $E_J=\hbar I_c/(2e)$ is the Josephson energy. 

The stochastic phase-dynamics analysis, which focuses on thermal effects, therefore applies in the regime $T>T_*$. The regime $T<T_*$, where quantum fluctuations dominate, requires a separate fully quantum-mechanical treatment and lies beyond the scope of this work. As shown in Ref.~\cite{ingold2}, when $K'=0$, the fully quantum $I$--$V$ relation reduces to the thermal $I$--$V$ relation in the limit of small voltages, $e|V|\ll k_BT$. We therefore expect Eq.~\eqref{eq:IV} to apply also to small voltages at finite temperatures.

\textit{\textcolor{blue}{Conclusion}}---
We have proposed the Josephson diode effect as a nonreciprocal probe of chirality in multiband superconductors with spontaneous time-reversal-symmetry breaking. The mechanism is the interference between Cooper-pair tunneling paths through different bands, which generates a chirality-sensitive second harmonic in the current-phase relation. 
The resulting diode efficiency changes sign under chirality reversal and can therefore be a nonreciprocal measure of chirality and a local probe of chiral domain structures.

Usually Josephson scanning tunneling microscopy (JSTM) probes the pairing amplitude \cite{gu2023,gu2025,massee2020,deng2024}. Recent works have shown that it can also measure a $\pi$ phase difference and its spatial configuration \cite{Wei2026,Liang2026}. Combining JSTM with the JDE would open a nonreciprocal route to detecting order-parameter relative phases other than $0$ and $\pi$ and to imaging their spatial distribution in superconductors. We expect similar mechanisms to be applicable to other bosonic or boson-like systems \cite{Larson2011,Pradhan2026,Hui2026}.

\textcolor{blue}{\textit{Acknowledgments}}---
We thank Zi Cai, Hua Jiang, Haiwen Liu, and Xi Dai for significant suggestions. We acknowledge the support of NSFC grants No.~92565305 and the Cultivation Project of Shanghai Research Center for Quantum Sciences (Grant No.~LZPY2024).

\end{document}